\documentclass[aps,prl,reprint,superscriptaddress,amsmath,amssymb,floatfix,nofootinbib]{revtex4-2}
\usepackage{graphicx}
\usepackage{microtype}
\usepackage{booktabs}
\usepackage{tikz}
\usetikzlibrary{arrows.meta,decorations.pathreplacing,calc,angles,quotes}
\usepackage[colorlinks=true,linkcolor=blue,citecolor=blue,urlcolor=blue]{hyperref}
\tikzset{spin/.style={circle,fill=black,inner sep=1.5pt},
         dual/.style={circle,draw=black,fill=white,inner sep=1.5pt}}
\makeatletter
\let\frontmatter@footnote@produce\frontmatter@footnote@produce@footnote
\@booleantrue\acknowledgments@sw
\makeatother

\newcommand{\arxiv}[2][]{\href{https://arxiv.org/abs/#2}{\texttt{arXiv:#2}}\if\relax\detokenize{#1}\relax\else\ \texttt{[#1]}\fi}
\newcommand{\Tr}{\mathrm{Tr}}

\newcommand{\FV}{\mathrm{FV}}
\newcommand{\dd}{\mathrm{d}}
\newcommand{\nn}[1]{\|#1\|}

\begin{document}
\raggedbottom
\setlength{\textfloatsep}{10pt plus 2pt minus 2pt}
\setlength{\intextsep}{10pt plus 2pt minus 2pt}
\setlength{\floatsep}{10pt plus 2pt minus 2pt}

\title{Integrability from supersymmetric duality II}

\author{Ilmar Gahramanov}
\email{ilmar.gahramanov@bogazici.edu.tr}
\affiliation{Department of Physics, Bo\u{g}azi\c{c}i University, 34342 Bebek, Istanbul, T\"urkiye}
\affiliation{Center for Mathematics and its Applications, Khazar University, Mehseti St. 41, AZ1096, Baku, Azerbaijan}
\author{Mustafa Mullahasanoglu}
\email{mustafa.mullahasanoglu@std.bogazici.edu.tr}
\affiliation{Department of Physics, Bo\u{g}azi\c{c}i University, 34342 Bebek, Istanbul, T\"urkiye}
\affiliation{Feza G\"ursey Center for Physics and Mathematics, Bo\u{g}azi\c{c}i University, 34684 \"Usk\"udar, Istanbul, T\"urkiye}


\begin{abstract}
We study integrable lattice spin models from the gauge/YBE correspondence in several limits of the nomes. The central charges are additive on the lattice and invariant under the star-triangle move. Near $p=q=1$ the partition function of the Bazhanov-Sergeev model on a torus is given by the central charges and two hyperbolic partition functions, one of them the Faddeev-Volkov model. For a particular scaling, the limit $p\to0$ reduces the model to chains solved by the continuous $q$-Hermite polynomials. The Fourier transformation relates Faddeev-Volkov chains at the isotropic point to the P\"oschl-Teller equation and, together with the $Z$-invariance, determines the stiffness of the two-dimensional model under assumptions of locality and analyticity. Finally, the charged index maps the $SU(3)$ confining duality to the star-triangle relation at squared nomes.
\end{abstract}

\maketitle

\section{Introduction}
\label{sec:intro}

The gauge/YBE correspondence relates integrable lattice spin models of statistical mechanics to supersymmetric quiver gauge theories \cite{Spiridonov:2010em,Yamazaki:2012cp,Yamazaki:2013nra,Gahramanov:2015cva}. The partition function of the lattice model is the partition function of the quiver gauge theory, and the star-triangle relation is the equality of the partition functions of dual theories. In \cite{Gahramanov:2022qge} the construction of solutions of the star-triangle relation from supersymmetric dualities was reviewed, see also \cite{Gahramanov:2017ysd,Yamazaki:2018xbx}. The correspondence was applied to the lens partition functions and the star-star relation \cite{Mullahasanoglu:2021xyf,Catak:2021coz}, to the decoration transformation and the flipping relation \cite{Catak:2024ygo,Catak:2025hoz,Catak:2025fye}, and to dual lattice models with multi-spin interactions \cite{Mullahasanoglu:2023nes,Mullahasanoglu:2025ont}. The star-triangle relation, the pentagon identity and supersymmetric gauge theories over the $p$-adic numbers were studied in \cite{Gahramanov:2026qnx,Gahramanov:2026deq,Gahramanov:2026olc}. In this paper we consider three questions which arise when one looks at the lattice model from the gauge theory side, and we add a remark on charge conjugation.

The first question concerns the central charges. The central charges $a$ and $c$ of a four-dimensional superconformal theory are encoded in the behavior of the index when both nomes of the elliptic gamma function tend to one. We show that the central charges are additive functions on the lattice which are invariant under the star-triangle move, and we obtain the expansion of the partition function on a periodic lattice near this point. Its general structure is known from \cite{ArabiArdehali:2015ybk,ArdehaliHong}. The new statement is that its coefficients are partition functions of hyperbolic lattice models, one of which is the Faddeev-Volkov model on the same lattice.

The second question concerns the limit when one of the nomes tends to zero. From the gauge theory side the index reduces to the half-index of a three-dimensional theory with a boundary. We show that for a particular scaling the lattice model reduces to chains which are solved by the continuous $q$-Hermite polynomials, and that the star-triangle relation becomes the composition law of these chains.

The third question concerns the thermodynamic limit, which we study for the chains with the Faddeev-Volkov weights. The mirror symmetry of the abelian gauge theories is the Fourier transformation which diagonalizes the transfer operator, the number of flavors is the length of the chain, and at a special point the partition function of the chain is the one of \cite{Russo:2016ueu}, which satisfies the P\"oschl-Teller equation. The same transformation gives a duality of the two-dimensional Faddeev-Volkov model on a torus with twisted boundary conditions, which extends the duality known for planar lattices \cite{Bazhanov:2007mh}. Together with the $Z$-invariance and the inversion relations, the duality determines the stiffness of the model under assumptions of locality and analyticity.

Finally, for the $SU(3)$ theory with four flavors the equality of the charged indices of Zwiebel \cite{Zwiebel:2011wa} is the star-triangle relation at the nomes $p^2$ and $q^2$. These topics are discussed in Sections~\ref{sec:central}, \ref{sec:pzero}, \ref{sec:PT} and \ref{sec:charge}, respectively.

\subsection{The Bazhanov-Sergeev model}
\label{sec:BS}

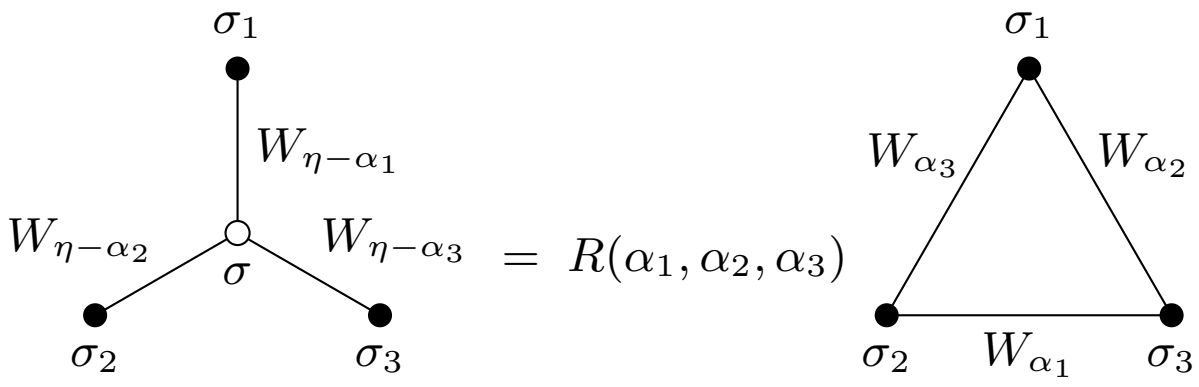
\begin{figure}[t]
\centering
\begin{tikzpicture}[scale=0.68,font=\small,
  spin/.style={circle,fill=black,inner sep=1.6pt},
  int/.style={circle,draw=black,fill=white,inner sep=1.6pt}]
\begin{scope}
\coordinate (c) at (0,0);
\coordinate (a1) at (90:1.6); \coordinate (a2) at (210:1.6); \coordinate (a3) at (330:1.6);
\draw (c)--(a1) node[midway,right]{\small $W_{\eta-\alpha_1}$};
\draw (c)--(a2) node[midway,above left=-1pt]{\small $W_{\eta-\alpha_2}$};
\draw (c)--(a3) node[midway,above right=-1pt]{\small $W_{\eta-\alpha_3}$};
\node[spin,label=above:$\sigma_1$] at (a1) {};
\node[spin,label=below:$\sigma_2$] at (a2) {};
\node[spin,label=below:$\sigma_3$] at (a3) {};
\node[int,label=below:$\sigma$] at (c) {};
\end{scope}
\node[anchor=west] at (2.4,-0.25) {$=\;R(\alpha_1,\alpha_2,\alpha_3)$};
\begin{scope}[xshift=7.7cm]
\coordinate (a1) at (90:1.6); \coordinate (a2) at (210:1.6); \coordinate (a3) at (330:1.6);
\draw (a2)--(a3) node[midway,below]{\small $W_{\alpha_1}$};
\draw (a1)--(a3) node[pos=0.35,right]{\small $W_{\alpha_2}$};
\draw (a1)--(a2) node[pos=0.35,left]{\small $W_{\alpha_3}$};
\node[spin,label=above:$\sigma_1$] at (a1) {};
\node[spin,label=below:$\sigma_2$] at (a2) {};
\node[spin,label=below:$\sigma_3$] at (a3) {};
\end{scope}
\end{tikzpicture}
\caption{The star-triangle relation \eqref{STR}. The spin at the open circle is integrated over.}
\label{fig:STR}
\end{figure}

The elliptic gamma function is \cite{Felder:1999qhl} 
\begin{equation}
\Gamma(z;p,q)=\prod_{i,j=0}^{\infty}\frac{1-z^{-1}p^{i+1}q^{j+1}}{1-zp^iq^j},\qquad |p|,|q|<1 .
\end{equation}
We will also need the $q$-Pochhammer symbol $(z;q)_\infty=\prod_{i=0}^\infty(1-zq^i)$. The spins $\sigma_i\in[0,2\pi]$ sit at the sites of the lattice, and the crossing parameter $\eta$ is defined by $e^{-2\eta}=pq$. The Boltzmann weights and the self-interaction of the Bazhanov-Sergeev model \cite{Bazhanov:2010kz} have the following form
\begin{align}
W_\alpha(\sigma_i,\sigma_j)&=\Gamma\big(e^{\alpha-\eta\pm i\sigma_i\pm i\sigma_j};p,q\big),\\
S(\sigma)&=\frac{(p;p)_\infty(q;q)_\infty}{4\pi\,\Gamma(e^{\pm2i\sigma};p,q)},
\end{align}
where $\Gamma(e^{\pm a\pm b};p,q)$ stands for the product of the four gamma functions with all choices of the signs. The weights satisfy the star-triangle relation
\begin{multline}
\int_0^{2\pi}\dd\sigma\,S(\sigma)\,W_{\eta-\alpha_1}(\sigma_1,\sigma)\,W_{\eta-\alpha_2}(\sigma_2,\sigma)\,W_{\eta-\alpha_3}(\sigma_3,\sigma)\\
=R(\alpha_1,\alpha_2,\alpha_3)\,W_{\alpha_1}(\sigma_2,\sigma_3)\,W_{\alpha_2}(\sigma_1,\sigma_3)\,W_{\alpha_3}(\sigma_1,\sigma_2),
\label{STR}
\end{multline}
where $\alpha_1+\alpha_2+\alpha_3=\eta$ and the normalization factor is $R(\alpha_1,\alpha_2,\alpha_3)=\prod_{k=1}^3\Gamma(e^{-2\alpha_k};p,q)$, see Figure~\ref{fig:STR}. The relation \eqref{STR} is the elliptic beta integral \cite{Spiridonov:2001}, see \cite{Spiridonov:2010em,Bazhanov:2010kz} for its form as a star-triangle relation.

In the gauge/YBE correspondence the relation \eqref{STR} is the equality of the superconformal indices of two dual theories. The left-hand side is the index of the $SU(2)$ theory with six fundamental chiral multiplets, and the right-hand side is the index of fifteen mesons without gauge degrees of freedom \cite{DolanOsborn,Gahramanov:2022qge}. The partition function of the lattice model is the superconformal index of an $SU(2)^N$ quiver gauge theory, where $N$ is the number of sites.

\section{Central charges and the limit \texorpdfstring{$p,q\to1$}{p, q to 1} of lattice models}
\label{sec:central}

Both central charges of a four-dimensional $\mathcal N=1$ superconformal theory enter the behavior of the index near $p=q=1$. On the lattice side this is the point where the Bazhanov-Sergeev model degenerates to the hyperbolic solutions of the star-triangle relation.

We write the nomes as
\begin{equation}
p=e^{-\beta b},\qquad q=e^{-\beta/b},\qquad Q=b+b^{-1},
\label{nomes}
\end{equation}
with $\beta,b>0$. The central charges are $a=\frac{3}{32}(3\,\Tr R^3-\Tr R)$ and $c=\frac{1}{32}(9\,\Tr R^3-5\,\Tr R)$ \cite{Anselmi:1997am}. For holographic theories the $O(1)$ parts of $a$ and $c$ at large $N$ were extracted from the single-trace index in \cite{ArabiArdehali:2014otj,ArabiArdehali:2014cey}. On the lattice the gauge integration requires care, since the integrand has flat directions, see Section~\ref{sec:limit}.

For the full index at $b=1$ the expansion reads
\begin{equation}
\log I=\frac{16\pi^2}{3\beta}\,(c-a)+\frac{4}{27}\,(3c+a)\,\beta+\dots ,
\label{cardy}
\end{equation}
where the dots stand for a term of order $\beta^0$, which is not fixed by the central charges. The leading term was obtained in \cite{DiPietro:2014bca} and the term linear in $\beta$ was proposed in \cite{ArabiArdehali:2015iow}. This form holds for non-chiral theories in which the function $L_h$, introduced in Section~\ref{sec:limit}, is nonnegative with an isolated zero at the origin \cite{ArabiArdehali:2015ybk}. Flat directions of $L_h$ give a term $\log\beta$ and change the expansion beyond the leading term, see \eqref{main}.

\subsection{Central charges of the lattice model}
\label{sec:lattice}

A spin is the holonomy of an $SU(2)$ gauge group, $S(\sigma)$ is the contribution of the vector multiplet, and a weight is the contribution of a bifundamental chiral multiplet \cite{Gahramanov:2022qge}. The weight $W_\alpha$ of the Bazhanov-Sergeev model is the index of four chiral multiplets of R-charge $R=1-\alpha/\eta$. To each edge $e$ we assign the variable
\begin{equation}
x_e=1-R_e\in(0,1),
\end{equation}
namely $x_e=\alpha/\eta$ for the weight $W_\alpha$ and $x_e=1-\alpha/\eta$ for the weight $W_{\eta-\alpha}$. The R-symmetry is free of gauge anomalies at the site $i$ if and only if
\begin{equation}
\sum_{e\ni i}x_e=2 ,
\label{anomaly}
\end{equation}
where the sum is over the edges attached to the site. On a $Z$-invariant lattice \cite{Baxter:1978xr} the condition \eqref{anomaly} holds identically in the rapidities, which are the mixing parameters of the R-symmetry with the flavor symmetries \cite{Yamazaki:2013nra}.

Let $N$ be the number of sites. Each edge is attached to two sites, therefore $\sum_e x_e=N$ and the traces over the fermions are
\begin{equation}
\Tr R=3N-4\sum_e x_e=-N,\qquad \Tr R^3=3N-4\sum_e x_e^3 .
\end{equation}
One obtains
\begin{gather}
c-a=\frac{N}{16},\nonumber\\
a=\frac{15}{16}\,N-\frac98\sum_e x_e^3,\qquad c=N-\frac98\sum_e x_e^3 .
\label{ac}
\end{gather}
The difference $c-a$ does not depend on the rapidities. The function $a$ is a sum of local terms over the sites and the edges of the lattice, and it is a cubic polynomial in the rapidity differences\footnote{Since the rapidities are free parameters, $a$ and $c$ are the trial central charges of Intriligator and Wecht \cite{Intriligator:2003jj}. They are the central charges of the infrared fixed point only at the maximum of $a$, and only if no gauge-invariant operator violates the unitarity bound there \cite{Kutasov:2003iy}.}. This is the structure of the free energy of a $Z$-invariant model, which is a sum of local contributions of the edges depending on the rapidity differences \cite{Baxter:1978xr}.

\paragraph{Star-triangle relation.} On the star side there are three gauginos and three groups of four chiral multiplets with $R-1=y_i-1$, where $y_i=\alpha_i/\eta$ and $y_1+y_2+y_3=1$. On the triangle side there are three groups of four mesons with $R-1=-y_i$ and three singlets with $R-1=2y_i-1$, which form the factor $R(\alpha_1,\alpha_2,\alpha_3)$. On both sides $\Tr R=-5$ and $\Tr R^3=4\sum_iy_i^3-12\sum_iy_i^2+3$. This 't Hooft anomaly matching, which for elliptic hypergeometric integrals follows from their modular properties \cite{Spiridonov:2012ww}, means that $a$ and $c$, with the singlets included, are invariant under the star-triangle move, i.e. they are $Z$-invariant quantities.

\subsection{\texorpdfstring{$a$}{a}-maximization and isoradial embeddings}
\label{sec:amax}

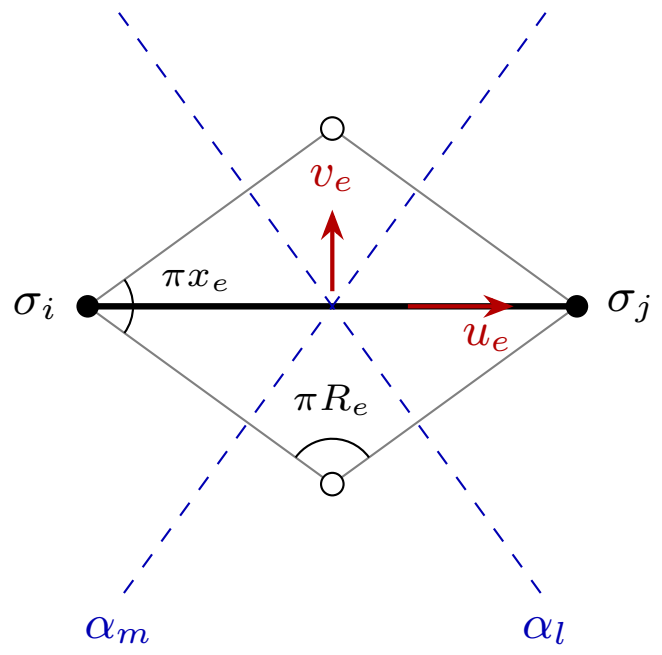
\begin{figure}[ht]
\centering
\begin{tikzpicture}[scale=2.0]
\coordinate (L) at (-0.809,0); \coordinate (R) at (0.809,0);
\coordinate (T) at (0,0.588); \coordinate (B) at (0,-0.588);
\draw[gray] (L)--(T)--(R)--(B)--cycle;
\draw[very thick] (L)--(R);
\draw[dashed,blue!70!black] ($(0,0)!1.2!(-0.588,0.809)$)--($(0,0)!1.2!(0.588,-0.809)$) node[below,font=\small]{$\alpha_l$};
\draw[dashed,blue!70!black] ($(0,0)!1.2!(0.588,0.809)$)--($(0,0)!1.2!(-0.588,-0.809)$) node[below,font=\small]{$\alpha_m$};
\pic[draw,angle radius=3mm] {angle=B--L--T}; \node[font=\scriptsize] at (-0.45,0.085) {$\pi x_e$};
\pic[draw,angle radius=3mm] {angle=R--B--L}; \node[font=\scriptsize] at (0,-0.31) {$\pi R_e$};
\draw[-{Stealth[length=2mm]},thick,red!70!black] (0.25,0.0)--(0.6,0.0) node[pos=0.75,below,font=\small]{$u_e$};
\draw[-{Stealth[length=2mm]},thick,red!70!black] (0.0,0.05)--(0.0,0.32) node[above,font=\small]{$v_e$};
\node[spin,label=left:$\sigma_i$] at (L) {}; \node[spin,label=right:$\sigma_j$] at (R) {};
\node[dual] at (T) {}; \node[dual] at (B) {};
\end{tikzpicture}
\caption{The rhombus of the edge $e=(ij)$ with the spins (black), the centers of the adjacent faces (white), the rapidity lines (dashed) and the unit vectors $u_e$, $v_e$ along the diagonals.}
\label{fig:rhombus}
\end{figure}

A $Z$-invariant lattice is defined by a set of rapidity lines \cite{Baxter:1978xr}. The spins are situated on one of the two classes of faces of the line arrangement, and each crossing of two lines carries one edge. To each edge we associate a rhombus with the angle $\pi x_e=\pi(1-R_e)$ at the two spins and the angle $\pi R_e$ at the two dual vertices, i.e. at the centers of the two adjacent faces. The R-charges satisfy the following two conditions
\begin{gather}
\sum_{e\ni i}\pi(1-R_e)=2\pi\quad\text{at each spin},\nonumber\\
\sum_{e\in f}\pi R_e=2\pi\quad\text{around each face}.
\end{gather}
The first one is the anomaly cancellation condition \eqref{anomaly}. The second one states that the superpotential term associated with the face $f$ has R-charge $2$. Geometrically the two conditions state that the rhombi close up around every vertex. Therefore any choice of rapidities with $0<R_e<1$ defines a rhombic tiling, i.e. an isoradial embedding of the lattice in the sense of Kenyon \cite{Kenyon:2002}, see Figure~\ref{fig:rhombus}. This relation is well known for brane tilings \cite{Hanany:2005ss,Kennaway:2007tq}. In the gauge/YBE correspondence it was used by Yamazaki \cite{Yamazaki:2012cp,Yamazaki:2018xbx}, who identified the spectral parameters with the R-charges via the zig-zag paths.

The exact R-symmetry follows from $a$-maximization \cite{Intriligator:2003jj}. On the lattice $a$ is concave on the admissible domain, since each edge contributes $-\frac98x_e^3$ with $x_e>0$ linear in the rapidities. The stationarity conditions $\sum_{e\in l}\epsilon_{e,l}\,x_e^2=0$, where $\epsilon_{e,l}=\pm1$ is the sign with which the rapidity of the line $l$ enters $x_e$, are the conditions $\Tr R^2F_l=0$ for the flavor symmetry of the line. The maximum is unique as a function of the $R$-charges, hence invariant under the symmetries of the lattice. For the square, triangular and honeycomb lattices this gives $R_e=1/2$, $2/3$, $1/3$ and $a=21/32$, $13/16$, $7/16$ per site. For the square lattice this is the isotropic point $x_e=1/2$, which is fixed by the duality of Section~\ref{sec:duality}, and the R-charges for the honeycomb and triangular lattices are exchanged by this duality.

The honeycomb and triangular lattices are related by the star-triangle move. A unit cell contains two honeycomb sites with $a=7/8$, or one triangular site and three singlet mesons of R-charge $2/3$ with $a=13/16+1/16=7/8$. The honeycomb sites are confining $SU(2)$ theories with six fundamental chiral multiplets \cite{Seiberg:1994pq}, and the determinants of the bifundamentals, of R-charge $2R_e$, sit at the unitarity bound.

\subsection{The limit \texorpdfstring{$\beta\to0$}{beta to 0} on a periodic lattice}
\label{sec:limit}

Throughout this subsection the periodic lattice is finite and connected, and $b$ and $x_e$ are fixed as $\beta\to0$. We consider the partition function of the Bazhanov-Sergeev model on such a lattice,
\begin{gather}
Z=\int_{[0,2\pi]^N}\prod_i \dd\sigma_i\,S(\sigma_i)\prod_{e=(ij)}W_e(\sigma_i,\sigma_j),\nonumber\\
S(\sigma)=\frac{(p;p)_\infty(q;q)_\infty}{4\pi}\,\theta(e^{2i\sigma};p)\,\theta(e^{-2i\sigma};q),
\end{gather}
where the self-interaction is written via the theta function $\theta(z;p)=(z;p)_\infty(p/z;p)_\infty$. The sum representation of the elliptic gamma function gives
\begin{align}
\log W_e&=\sum_{m\ge1}\frac{2}{m}\,i_{x_e}(m\beta)\Big[\cos m(\sigma_i+\sigma_j)\nonumber\\
&\qquad\qquad+\cos m(\sigma_i-\sigma_j)\Big], \nonumber\\
i_x(t)&=\frac{\sinh(tQx/2)}{2\sinh(tb/2)\sinh(t/2b)} ,
\label{logW}
\end{align}
where $i_x(t)$ is the single-letter index of a chiral multiplet of R-charge $1-x$.

\paragraph{Summation formula.} Let $h(t)$ be an even function which is analytic in a strip $|{\rm Im}\,t|<\delta$ and integrable on the real line. The Poisson summation formula gives \cite{Zagier}
\begin{equation}
\sum_{m\ge1}\beta\,h(m\beta)=\int_0^\infty h(t)\,\dd t-\frac{\beta}{2}\,h(0)+O(e^{-\kappa/\beta})
\label{EM}
\end{equation}
with some $\kappa>0$. There are no power corrections in $\beta$, and as a result the expansions \eqref{first}, \eqref{second} and \eqref{site} below terminate. We will also need the expansion $2i_x(t)/t=2Qx/t^2+\nu_x+O(t^2)$ at small $t$, where
\begin{equation}
\nu_x=\frac{Qx}{12}\big(Q^2x^2-Q^2+2\big).
\end{equation}

\paragraph{Pairs of gamma functions.} Write $r=(pq)^{(1-x)/2}$. For a fixed angle $0<\theta<2\pi$ we apply \eqref{EM} to the regular part of $2i_x(t)/t$ and obtain
\begin{equation}
\log\Gamma(re^{\pm i\theta};p,q)=\frac{2Qx}{\beta}\,g(\theta)-\frac{\beta}{2}\nu_x+O(e^{-\kappa/\beta}),
\label{first}
\end{equation}
where $g(\theta)=\pi^2/6-\pi\theta/2+\theta^2/4$. For an angle of order $\beta$, namely $\theta=\beta s$ with $s$ fixed, one obtains instead
\begin{multline}
\log\Gamma(re^{\pm i\beta s};p,q)=\frac{\pi^2Qx}{3\beta}+\log w_x(s)\\
-\frac{\beta}{2}\big(\nu_x-Qx\,s^2\big)+O(e^{-\kappa/\beta}),
\label{second}
\end{multline}
with the following function
\begin{equation}
\log w_x(s)=\int_0^\infty\Big[\frac{\sinh(tQx/2)\cos(ts)}{t\,\sinh(tb/2)\sinh(t/2b)}-\frac{2Qx}{t^2}\Big]\dd t .
\label{w}
\end{equation}
The function $w_x(s)$ is a product of two hyperbolic gamma functions. It is the Boltzmann weight of the Faddeev-Volkov model \cite{Bazhanov:2007mh}, where $x$ plays the role of the spectral parameter. The relations \eqref{first} and \eqref{second} are a form of the $SL(3,\mathbb Z)$ transformation of the elliptic gamma function \cite{Felder:1999qhl}.

\paragraph{Site factor.} The Jacobi triple product identity and the Poisson resummation give, for $|\sigma|<\pi/2$,
\begin{multline}
S(\sigma)=\frac{1}{2\beta}\,\exp\Big(\frac{\beta Q}{8}-\frac{\pi^2Q}{2\beta}-\frac{2Q\sigma^2}{\beta}\Big)\\
\times4\sinh\frac{2\pi\sigma}{\beta b}\,\sinh\frac{2\pi\sigma b}{\beta}\;\big(1+O(e^{-\kappa/\beta})\big).
\label{site}
\end{multline}
Away from $\sigma=0,\pi$ one has instead
\begin{equation}
S(\sigma)=\frac{1}{2\beta}\,\exp\Big(\frac{\beta Q}{8}-\frac{\pi^2Q}{6\beta}-\frac{2Q}{\beta}\,g(2\sigma)\Big)
\end{equation}
up to exponentially small corrections.

\paragraph{Leading order and the flat direction.} We collect the terms of order $1/\beta$ and write $\sigma_i=2\pi u_i$. To exponential order the integrand is
\begin{gather}
\exp\Big(\frac{\pi^2QN}{6\beta}-\frac{2\pi^2Q}{\beta}\,L_h(u)\Big), \nonumber\\
L_h(u)=\sum_{e=(ij)}x_e\big[\vartheta(u_i+u_j)+\vartheta(u_i-u_j)\big]-\sum_i\vartheta(2u_i),
\end{gather}
where $\vartheta(u)=\{u\}(1-\{u\})$ and $\{u\}$ stands for the fractional part of $u$. The function $L_h$ is the Rains function \cite{Rains:2009}. Ardehali showed \cite{ArabiArdehali:2015ybk} that for $L_h\ge0$ the leading term is $8\pi^2Q(c-a)/3\beta$, the first term of \eqref{cardy} at $b=1$, and the subleading term is $d\,\log(1/\beta)$, where $d$ is the dimension of the locus of minima. With $\nn{u}$ the distance from $u$ to the nearest integer one checks
\begin{equation}
\vartheta(u+v)+\vartheta(u-v)-\tfrac12\big[\vartheta(2u)+\vartheta(2v)\big]=\big|\,\nn{u}-\nn{v}\,\big| ,
\end{equation}
which together with the condition \eqref{anomaly} gives
\begin{equation}
L_h(u)=\sum_{e=(ij)}x_e\,\big|\,\nn{u_i}-\nn{u_j}\,\big|\;\ge 0 .
\label{Lh}
\end{equation}
Therefore the leading term of the partition function is fixed by $c-a=N/16$. However, on a connected lattice $L_h$ vanishes on the whole locus $\nn{u_i}=\nn{u_j}$ for all $i$, $j$, i.e. $\sigma_i=\pm\sigma$ modulo $2\pi$ with $0\le\sigma\le\pi$, and not only at the origin. For a single star with vanishing external holonomies one finds $L_h=2\nn{u}$ with an isolated minimum.

\paragraph{Neighborhood of the flat direction.} Let $\sigma_i=\sigma+\beta s_i$ with $0<\sigma<\pi$ fixed. On each edge the two gamma functions with the angle $\sigma_i+\sigma_j$ are described by \eqref{first} and the two with the angle $\sigma_i-\sigma_j$ by \eqref{second}. By the condition \eqref{anomaly} the terms quadratic in $s$ which come from \eqref{first} and from the site factors combine to $-\frac{Q\beta}{2}x_e(s_i-s_j)^2$ on each edge. They cancel the term $+\frac{Q\beta}{2}x_e(s_i-s_j)^2$ of \eqref{second}. The integrand becomes
\begin{equation}
e^{\Lambda(\beta)}\,(2\beta)^{-N}\prod_{e=(ij)}w_{x_e}(s_i-s_j),
\label{flat}
\end{equation}
where
\begin{equation}
\Lambda(\beta)=\frac{8\pi^2Q}{3\beta}\,(c-a)+\frac{2\beta Q}{27}\Big[Q^2(3c-2a)+9(a-c)\Big].
\label{Lambda}
\end{equation}
The expression \eqref{flat} does not depend on $\sigma$. At $b=1$ the function $\Lambda$ reduces to the two terms of \eqref{cardy}. The term linear in $\beta$ is $\beta E$, where $E$ is the supersymmetric Casimir energy \cite{ArabiArdehali:2015iow,Assel:2014paa,Brunner:2016nyk}.

\paragraph{Neighborhood of the origin.} Let $\sigma_i=\beta s_i$. Now all four gamma functions on each edge are described by \eqref{second}. The Gaussian factors cancel in the same way, and the integrand is $e^{\Lambda}F(s)$ with
\begin{multline}
F(s)=\prod_i 2\sinh\frac{2\pi s_i}{b}\,\sinh 2\pi b s_i\\
\times\prod_{e=(ij)}w_{x_e}(s_i+s_j)\,w_{x_e}(s_i-s_j) .
\label{F}
\end{multline}
These are the weights of the hyperbolic solution of the star-triangle relation \cite{Spiridonov:2010em}, and \eqref{F} is the integrand of the three-sphere partition function \cite{Dolan:2011rp,Gahramanov:2013gpo}. At a large common shift of all $s_i$, which breaks $SU(2)^N$ to $U(1)^N$, $F$ approaches $2^{-N}$ times the product of the Faddeev-Volkov weights \cite[Section~4.2]{Yamazaki:2012cp}. For the star-triangle relation the two regimes and their quasi-classical limits, integrable equations on quad-graphs \cite{Adler:2002}, were discussed by Bazhanov, Kels and Sergeev \cite{Bazhanov:2016ajm}, see also \cite{Gahramanov:2016ilb,Bozkurt:2020gyy,Cetin:2026cix}. On a periodic lattice both contribute to the same partition function.

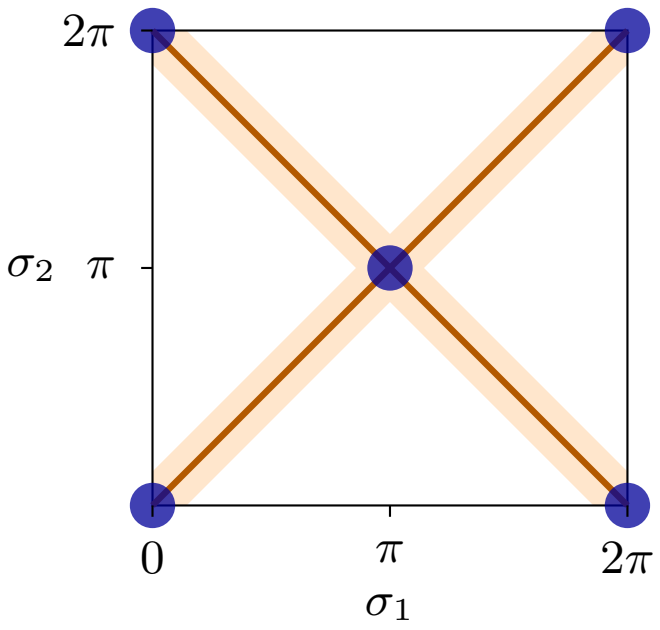
\begin{figure}[t]
\centering
\begin{tikzpicture}[scale=0.5]
\fill[orange!20] (0,0) -- (0.45,0) -- (6.283,5.833) -- (6.283,6.283) -- (5.833,6.283) -- (0,0.45) -- cycle;
\fill[orange!20] (0,6.283) -- (0,5.833) -- (5.833,0) -- (6.283,0) -- (6.283,0.45) -- (0.45,6.283) -- cycle;
\draw (0,0) rectangle (6.283,6.283);
\draw[very thick,orange!70!black] (0,0)--(6.283,6.283);
\draw[very thick,orange!70!black] (0,6.283)--(6.283,0);
\foreach \p in {(0,0),(6.283,0),(0,6.283),(6.283,6.283),(3.1416,3.1416)}
  \fill[blue!60!black,opacity=0.75] \p circle (0.3);
\foreach \t/\l in {0/0,3.1416/\pi,6.283/2\pi} {
  \draw (\t,0)--(\t,-0.15); \node[below] at (\t,-0.25) {$\l$};
  \ifdim\t pt>0pt \draw (0,\t)--(-0.15,\t); \node[left] at (-0.25,\t) {$\l$};\fi}
\node at (3.1416,-1.35) {$\sigma_1$}; \node at (-1.6,3.1416) {$\sigma_2$};
\end{tikzpicture}
\caption{The integration region for two spins. The locus of minima $\sigma_2=\pm\sigma_1$ (orange) and its tube of width $\beta$ give the Faddeev-Volkov term $\pi Z_{\FV}/\beta$ in \eqref{main}. The end points $\sigma=0,\pi$ (blue), related by the Weyl group and the center, give the hyperbolic term $2Z^{\rm reg}_{\rm hyp}$. At fixed distance from this locus the integrand is exponentially small.}
\label{fig:flat}
\end{figure}

\paragraph{Expansion of the partition function.} The locus of minima consists of $2^N$ segments $\sigma_i=\epsilon_i\sigma$ with $\epsilon_i=\pm1$ and $0<\sigma<\pi$, which are permuted by the Weyl group. Their end points $\sigma=0$ and $\sigma=\pi$ are related by the center of the gauge group. We integrate \eqref{flat} over the transverse directions and along the segments, and \eqref{F} near the end points, see Figure~\ref{fig:flat}. Assuming that the local estimates are uniform on the matching regions and that their integrated remainders are exponentially small, we obtain
\begin{equation}
Z=e^{\Lambda(\beta)}\Big[\frac{\pi}{\beta}\,Z_{\FV}+2\,Z_{\rm hyp}^{\rm reg}\Big]\big(1+O(e^{-\kappa/\beta})\big),
\label{main}
\end{equation}
where
\begin{gather}
Z_{\FV}=\int\prod_{i\ge2}\dd s_i\prod_{e=(ij)}w_{x_e}(s_i-s_j)\Big|_{s_1=0}, \nonumber\\
\int_{|s_1|<s_0}F(s)\,\dd^Ns=s_0\,Z_{\FV}+Z_{\rm hyp}^{\rm reg}+O(e^{-\kappa s_0}).
\label{ZFV}
\end{gather}
Here $Z_{\FV}$ is the partition function of the Faddeev-Volkov model on the same lattice with the zero mode removed, and the second relation, at large $s_0$, defines the regularized partition function of the hyperbolic model. Thus near $p=q=1$ the partition function is $e^{\Lambda(\beta)}$, which is fixed by the central charges, times a simple pole and a constant in $\beta$, up to exponentially small terms. After extracting $e^{\Lambda}$, the end-point regions $|\sigma_1|<\beta s_0$ and $|\sigma_1-\pi|<\beta s_0$ give $2s_0Z_{\FV}+2Z_{\rm hyp}^{\rm reg}$ and the rest of the segments gives $(\pi/\beta-2s_0)Z_{\FV}$, so that $s_0$ cancels.

The pole gives the term $\log(1/\beta)$ found in \cite{ArabiArdehali:2015ybk} for a one-dimensional locus of minima, and the dependence on $s_0$ is the divergence of the three-dimensional partition function discussed there. A bracket of the same form was obtained in that work for the $SO(3)$ theory with two flavors, where it was also suggested that the locus of minima is related to the Coulomb branch. The termination of the bracket in $\beta$ is similar to the one found in \cite{ArabiArdehali:2015iow} for free multiplets. The general structure, a sum of three-dimensional partition functions over regions of the moduli space, was obtained in \cite{ArdehaliHong}. The new statement is the identification of the two coefficients with lattice partition functions: the residue of the pole of $e^{-\Lambda}Z$ is $\pi$ times the partition function of the abelian theory on the Coulomb branch, the Faddeev-Volkov model on the same lattice.

In the gauge theory the first term comes from the Coulomb branch, where $SU(2)^N$ is broken to $U(1)^N$ by the common holonomy, and the second from the origin. Thus the Faddeev-Volkov model, obtained from the hyperbolic limit by Higgsing in \cite{Yamazaki:2012cp}, appears directly in the pole term of the Bazhanov-Sergeev partition function. Applying \eqref{main} to two periodic lattices related by a star-triangle move and using the anomaly matching of Section~\ref{sec:lattice}, one finds that $Z_{\FV}$ and $Z_{\rm hyp}^{\rm reg}$ are multiplied by the same factor under the move, so that each term of \eqref{main} is separately $Z$-invariant.

\section{The limit \texorpdfstring{$p\to0$}{p to 0} and trigonometric lattice models}
\label{sec:pzero}

We now consider the limit $p\to0$ with $q$ fixed. In \cite{Dogan:2026alu} this limit was studied for s-confining theories. The elliptic hypergeometric integrals reduce to basic hypergeometric integrals, the index becomes the half-index of a three-dimensional $\mathcal N=2$ theory with a boundary \cite{Gadde:2013wq,Dimofte:2017tpi}, and the scaling of the fugacities with $p$ determines the boundary conditions. Basic hypergeometric integral identities from three-dimensional dualities and the corresponding solutions of the star-triangle relation were studied in \cite{Gahramanov:2015cva,Gahramanov:2016wxi,Gahramanov:2017idz}, and the trigonometric, rational and ordinary hypergeometric reductions in \cite{Eren:2019ibl,Catak:2021coz,Mullahasanoglu:2024stv}.

\subsection{Boltzmann weights at \texorpdfstring{$p\to0$}{p to 0}}
\label{sec:weights}

Since the spectral parameters are complex, the exponents of $p$ and $q$ can be scaled independently. We write
\begin{gather}
W_e(\sigma_i,\sigma_j)=\prod_{\pm,\pm}\Gamma\big(t_e\,e^{\pm i\sigma_i\pm i\sigma_j};p,q\big),\nonumber\\
t_e=p^{(1-X_e)/2}\,c_e ,
\end{gather}
where $c_e$ does not depend on $p$ and $-1\le X_e\le1$. The balancing condition at the site $i$ reads
\begin{equation}
\sum_{e\ni i}X_e=2,\qquad \prod_{e\ni i}c_e^2=q^{k_i-2},
\label{balance}
\end{equation}
where $k_i$ stands for the number of edges attached to the site. The first condition is \eqref{anomaly} for the R-charge $1-X_e$ used to take the limit.

For fixed $c\ne0$ the elliptic gamma function has the following limits \cite{Dogan:2026alu}
\begin{equation}
\lim_{p\to0}\Gamma(p^{\alpha}c;p,q)=
\begin{cases}
1/(c;q)_\infty , & \alpha=0,\\
1, & 0<\alpha<1,\\
(q/c;q)_\infty , & \alpha=1.
\end{cases}
\end{equation}
Therefore an edge with $X_e=1$ (Neumann) carries the weight
\begin{equation}
W^{\rm N}_{c}(\sigma_i,\sigma_j)=\prod_{\pm,\pm}\big(c\,e^{\pm i\sigma_i\pm i\sigma_j};q\big)_\infty^{-1},\qquad |c|<1,
\end{equation}
and an edge with $-1<X_e<1$ (trivial) is removed. An edge with $X_e=-1$ (Dirichlet) carries the weight $\prod_{\pm,\pm}(q\,c^{-1}e^{\pm i\sigma_i\pm i\sigma_j};q)_\infty$.
The self-interaction tends to the contribution of the vector multiplet with the Neumann boundary condition,
\begin{equation}
S(\sigma)\,\dd\sigma\;\to\;\dd\mu(\sigma)=\frac{(q;q)_\infty}{4\pi}\,\big(e^{2i\sigma};q\big)_\infty\big(e^{-2i\sigma};q\big)_\infty\,\dd\sigma .
\label{mu}
\end{equation}
At a site without trivial edges \eqref{balance} gives $n_{\rm N}-n_{\rm D}=2$ for the numbers of the Neumann and Dirichlet edges, which is the cancellation of the boundary gauge anomaly. The same holds if the trivial edges at each site have vanishing total $X_e$, as for the chains below, and then the partition function of the limiting lattice model is the half-index of a three-dimensional quiver gauge theory, in agreement with \cite{Okazaki:2023hiv,Dogan:2026alu}. At a site with three edges the three values $X_e=\pm1$ cannot add up to two, and in Section~\ref{sec:STRlimit} we consider two nontrivial degenerations of the star-triangle relation, one with a trivial leg and one with a scaled external spin.

\subsection{Chains and the continuous \texorpdfstring{$q$}{q}-Hermite polynomials}
\label{sec:chains}

Consider the square lattice with $X_e=1$ on the horizontal edges and $X_e=0$ on the vertical edges. The vertical edges are trivial, and the lattice decouples into rows. Each row is a ring of $M$ sites with the measure \eqref{mu} and the Neumann weights $W^{\rm N}_{c_k}$ on the edges, where $k=1,\dots,M$ and $|c_k|<1$.

The ring is solved by the continuous $q$-Hermite polynomials $H_n(\cos\sigma|q)$ \cite{GasperRahman}. They are orthogonal with respect to the measure \eqref{mu},
\begin{equation}
\int_0^{2\pi}H_m(\cos\sigma|q)H_n(\cos\sigma|q)\,\dd\mu(\sigma)=(q;q)_n\,\delta_{mn},
\end{equation}
and the Neumann weight is their Poisson kernel,
\begin{equation}
W^{\rm N}_c(\sigma,\sigma')=\sum_{n\ge0}\frac{c^n\,H_n(\cos\sigma|q)H_n(\cos\sigma'|q)}{(c^2;q)_\infty\,(q;q)_n} .
\label{mehler}
\end{equation}
Therefore the transfer operator of the chain is diagonal in the basis of the polynomials $H_n$ with the eigenvalues $c^n/(c^2;q)_\infty$. The partition function of the ring is
\begin{equation}
Z_{\rm ring}=\sum_{n\ge0}\prod_{k=1}^M\frac{c_k^n}{(c_k^2;q)_\infty}=\frac{1}{1-c_1\cdots c_M}\prod_{k=1}^M\frac{1}{(c_k^2;q)_\infty} ,
\label{ring}
\end{equation}
and the partition function of the lattice tends to the product of the expressions \eqref{ring} over the rows. The factors $(c_k^2;q)_\infty^{-1}$ count the determinants of the bifundamentals with their derivatives, and the first factor counts the powers of the trace around the ring.

\paragraph{$q$-oscillator.} Let $\chi=2\cos\sigma$ and define $\mathsf a^\dagger H_n=H_{n+1}$ and $\mathsf aH_n=(1-q^n)H_{n-1}$. The three-term recurrence relation of the polynomials $H_n$ gives
\begin{equation}
\chi=\mathsf a+\mathsf a^\dagger,\qquad \mathsf a\mathsf a^\dagger-q\,\mathsf a^\dagger\mathsf a=1-q ,
\end{equation}
which is the so-called $q$-oscillator algebra. The transfer operator with the kernel $W^{\rm N}_c$ and the measure \eqref{mu} is
\begin{equation}
T_c=\frac{c^{\hat n}}{(c^2;q)_\infty},\qquad \hat nH_n=nH_n .
\label{Tc}
\end{equation}
Thus the Neumann weight is the Euclidean propagator of the $q$-oscillator, and the spectral parameter plays the role of the Euclidean time $\tau=\log(1/c)$. At $q\to1$, after the standard rescaling of $\cos\sigma$ \cite{GasperRahman}, the normalized kernel $(c^2;q)_\infty W^{\rm N}_c$ reduces to the Mehler kernel. The same $q$-oscillator appears in the double-scaled SYK model \cite{Berkooz:2018jqr}.

\subsection{The star-triangle relation at \texorpdfstring{$p\to0$}{p to 0}}
\label{sec:STRlimit}

Two scalings of the elliptic beta integral were considered in \cite{Dogan:2026alu}. We write them with $t_{1,2}=c_1e^{\pm i\sigma_1}$ and $t_{3,4}=c_2e^{\pm i\sigma_2}$ fixed.

\paragraph{Askey-Wilson integral.} Let $t_5$ and $t_6$ scale as $p^{1/2}$. The third edge of the star is trivial, and the star-triangle relation reduces to the Askey-Wilson integral \cite{AskeyWilson}, which can be written as
\begin{multline}
\int_0^{2\pi}W^{\rm N}_{c_1}(\sigma_1,\sigma)\,W^{\rm N}_{c_2}(\sigma,\sigma_2)\,\dd\mu(\sigma)\\
=\frac{(c_1^2c_2^2;q)_\infty}{(c_1^2;q)_\infty(c_2^2;q)_\infty}\,W^{\rm N}_{c_1c_2}(\sigma_1,\sigma_2) .
\label{AW}
\end{multline}
This is the composition law of the transfer operators \eqref{Tc}, i.e. $T_{c_1}T_{c_2}$ is equal to $T_{c_1c_2}$ times the prefactor in \eqref{AW}. Its interpretation as an identity of half-indices is due to Okazaki and Smith \cite{Okazaki:2023hiv}, see also \cite{Okazaki:2026rbd}. In particular the transfer operators $T_c$ commute.

\paragraph{Nassrallah-Rahman integral.} Let $t_5=d$ be fixed and $t_6=pq/(c_1^2c_2^2d)$, so that the third spin of the star is scaled together with $p$. The star-triangle relation reduces to the Nassrallah-Rahman integral \cite{NassrallahRahman}, which deforms the composition law \eqref{AW} by a site field $(c_1^2c_2^2d\,e^{\pm i\sigma};q)_\infty/(d\,e^{\pm i\sigma};q)_\infty$. In the gauge theory the field is one chiral multiplet with the Neumann and one with the Dirichlet boundary condition.

\section{Chains, mirror symmetry and the \texorpdfstring{P\"oschl}{Poschl}-Teller equation}
\label{sec:PT}

We now consider chains with the Faddeev-Volkov weights. Russo and Tierz showed \cite{Russo:2016ueu} that the partition function of the three-dimensional $\mathcal N=4$ supersymmetric QED with $2N$ flavors on the three-sphere is a conical function, that it satisfies a Schr\"odinger equation with the P\"oschl-Teller potential \cite{Poschl:1933zz}, and that it has a second-order phase transition at $N\to\infty$, see also \cite{SantilliTierz} for the relation to the $A_1$ hyperbolic Calogero-Moser system. We show that these are statements about the thermodynamic limit of a chain, and we extend the main tool, the Fourier transformation of the weights, to the two-dimensional model\footnote{In this section $N$ stands for one half of the length of the chain, in agreement with the notations of that work. The letter $\eta$ stands for a twist and not for the crossing parameter of Section~\ref{sec:BS}.}.

\subsection{Fourier transformation of the weights}
\label{sec:fourier}

The transfer operator of a chain is diagonalized by the Fourier transformation, and for $0<x<1$ the Fourier transform of the weight is again a weight,
\begin{equation}
\int_{-\infty}^{\infty}w_x(s)\,e^{iks}\,\dd s=\big[w_{2x-1}(0)\big]^{1/2}\,w_{1-x}\Big(\frac{k}{2\pi}\Big),
\label{FT}
\end{equation}
where $w_{-x}=1/w_x$. This is the Fourier transformation of the quantum dilogarithm \cite{Faddeev:2000if,Bazhanov:2007mh}. In the gauge theory \eqref{FT} is the mirror symmetry \cite{Aharony:1997bx} between $\mathcal N=2$ SQED with one flavor, with the Fayet-Iliopoulos parameter $k/2\pi$, and three chiral multiplets: $w_{1-x}$ is the contribution of the two monopole operators and the prefactor that of the meson. On the lens space $L(r,-1)$ this duality and the corresponding pentagon identity were studied in \cite{Cetin:2026ctu}. Both sides of \eqref{FT} satisfy the same difference equations in $k$, which follow from the shift relations of $w_x$, and the prefactor is fixed by the residue of $w_x$ at $s=iQ(1-x)/2$, which determines their behavior at $k\to\infty$.

\paragraph{Isotropic point.} At $b=1$ and $x=1/2$ the weight is elementary. The integral \eqref{w} gives $\log w_{1/2}(0)=-\log2$ and $\partial_s\log w_{1/2}(s)=-\pi\tanh\pi s$, hence
\begin{equation}
w_{1/2}(s)\big|_{b=1}=\frac{1}{2\cosh\pi s} ,
\label{cosh}
\end{equation}
the contribution of a hypermultiplet, and \eqref{FT} becomes the self-duality of \eqref{cosh}.

\subsection{Twisted chains}
\label{sec:twisted}

Consider a ring of $M$ sites with the spins $s_j\in\mathbb R$ and the weights $w_{x_j}(s_j-s_{j+1})\,e^{im_j(s_j-s_{j+1})}$ on the edges, where $0<x_j<1$ and $m_j$ are real. We impose the twisted boundary condition $s_{M+1}=s_1+\eta$ and remove the zero mode by $s_1=0$. The partition function is a convolution of the weights, and \eqref{FT} gives
\begin{equation}
Z_{\rm chain}(\eta;m)=C\int_{-\infty}^\infty\frac{\dd k}{2\pi}\,e^{ik\eta}\prod_{j=1}^Mw_{1-x_j}\Big(\frac{k+m_j}{2\pi}\Big),
\label{rankone}
\end{equation}
where $C=\prod_j[w_{2x_j-1}(0)]^{1/2}$.
The two sides are the partition functions of mirror dual theories \cite{Intriligator:1996ex,Aharony:1997bx}: the abelian necklace quiver with $M$ nodes, and $U(1)$ with $M$ flavors, Fayet-Iliopoulos parameter $\eta$ and masses $m_j/2\pi$. Thus for the chains the mirror symmetry is the Fourier transformation which diagonalizes the transfer operator. The number of flavors is the length of the chain, and the limit of many flavors is the thermodynamic limit.

\subsection{The isotropic point and the \texorpdfstring{P\"oschl}{Poschl}-Teller equation}
\label{sec:conical}

Let $b=1$, $x_j=1/2$ and $M=2N$, and let the parameters $m_j$ take the values $+m$ and $-m$ on $N$ edges each, where $m>0$ is the mass parameter of \cite{Russo:2016ueu}. The integral \eqref{rankone} takes the form
\begin{gather}
Z_{\rm chain}=\frac{1}{2\pi\,2^{N}}\,Z_N(m,\eta),\nonumber\\
Z_N(m,\eta)=\int_{-\infty}^\infty\frac{e^{i\eta k}\,\dd k}{(\cosh k+\cosh m)^N} ,
\label{RT}
\end{gather}
which is the integral studied in that work, where it was expressed via a conical function. The function $Z_N$ satisfies
\begin{equation}
\Big[\frac{\dd^2}{\dd m^2}+2N\coth m\,\frac{\dd}{\dd m}+\eta^2+N^2\Big]Z_N=0 ,
\label{radial}
\end{equation}
and the function $\psi_N=(\sinh m)^NZ_N$ satisfies the Schr\"odinger equation with the hyperbolic P\"oschl-Teller potential,
\begin{equation}
-\psi_N''+\frac{N(N-1)}{\sinh^2m}\,\psi_N=\eta^2\,\psi_N .
\label{PTeq}
\end{equation}
For the chain the coordinate is the mass, the energy is the square of the twist, and the coupling is fixed by the length. The relation $\partial_mZ_N=-N\sinh m\,Z_{N+1}$, which follows from \eqref{RT}, gives $\psi_{N+1}=-\frac1N(\partial_m-N\coth m)\psi_N$, the ladder operator between the couplings $N(N-1)$ and $N(N+1)$. Thus adding two sites is a Darboux transformation, and $Z_N$ follows from $\psi_1=2\pi\sin(m\eta)/\sinh(\pi\eta)$ by $N-1$ such transformations. The differential part of \eqref{radial} is the radial Laplacian on the hyperbolic space of dimension $2N+1$, and $Z_N(m,\eta)/Z_N(0,\eta)$ is its zonal spherical function.

\subsection{The thermodynamic limit}
\label{sec:thermo}

\begin{figure}[ht]
\centering
\begin{tikzpicture}[xscale=1.45,yscale=0.8]
\fill[orange!15] plot[domain=0.33:3.2,samples=60] (\x,{1/sinh(\x)}) -- (3.2,3.2) -- (0.33,3.2) -- cycle;
\fill[blue!8] plot[domain=0.33:3.2,samples=60] (\x,{1/sinh(\x)}) -- (3.2,0) -- (0,0) -- (0,3.2) -- (0.33,3.2) -- cycle;
\draw[-{Stealth[length=2mm]}] (0,0)--(3.4,0) node[right]{$m$};
\draw[-{Stealth[length=2mm]}] (0,0)--(0,3.4) node[above]{$\lambda=\eta/N$};
\draw[very thick,red!70!black] plot[domain=0.33:3.2,samples=60] (\x,{1/sinh(\x)});
\node[red!70!black,font=\small] at (2.1,1.05) {$\lambda\sinh m=1$};
\node[align=center,font=\small] at (2.25,2.5) {oscillating $Z_N$,\\ zeros in $m$};
\node[align=center,font=\scriptsize] at (0.6,0.38) {monotonic,\\ no zeros};
\end{tikzpicture}
\caption{The phase diagram of the chain at $N\to\infty$. Below the critical line \eqref{critical} the partition function is monotonic in $m$. Above it $Z_N$ oscillates in $m$.}
\label{fig:phase}
\end{figure}
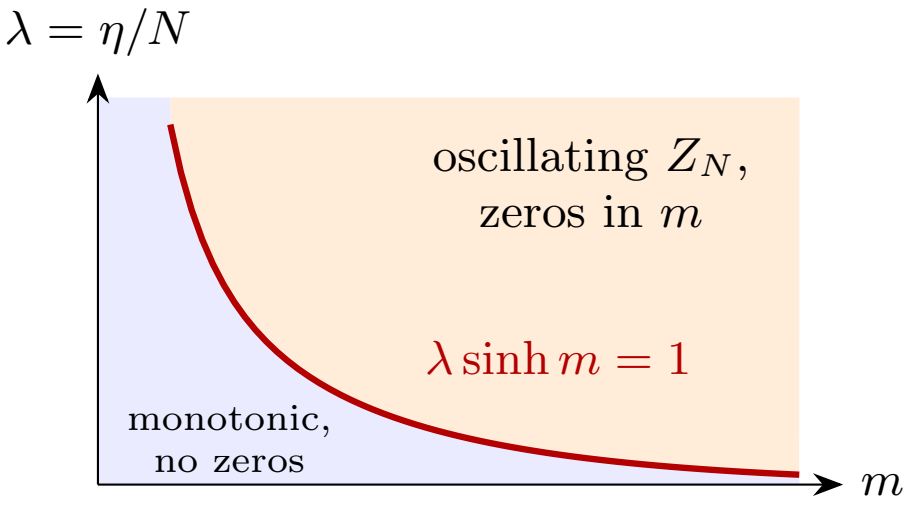

As $N\to\infty$ with $\lambda=\eta/N\ge0$ fixed, the equation \eqref{PTeq} becomes semi-classical, with $1/N$ in the role of the Planck constant. The classical turning point is
\begin{equation}
\lambda\sinh m=1 .
\label{critical}
\end{equation}
This is the critical line found in \cite{Russo:2016ueu}, see Figure~\ref{fig:phase}. For $\lambda\sinh m<1$ the mass $m$ is in the classically forbidden region. The partition function is monotonic, and the WKB approximation gives the free energy $F=-\log Z_N$
\begin{equation}
\frac1N\frac{\partial F}{\partial m}=\frac{\cosh m-\sqrt{1-\lambda^2\sinh^2m}}{\sinh m},\qquad \lambda\sinh m<1 .
\end{equation}
For $\lambda\sinh m>1$ the mass $m$ is in the classically allowed region. The partition function oscillates, and the free energy of its envelope gives
\begin{equation}
\frac1N\frac{\partial F}{\partial m}=\coth m,\qquad \lambda\sinh m>1 .
\end{equation}
The first derivative of the free energy is continuous on the line \eqref{critical}, and the second one diverges as an inverse square root as the line is approached from below. This is the second-order transition of \cite{Russo:2016ueu}, which for the chain is a transition in the twist per pair of sites at fixed mass. Above the line, for $m>{\rm arcsinh}(1/\lambda)$, the zeros of $Z_N$ in $m$ have the density $\varrho(m)=\frac{N}{\pi}\sqrt{\lambda^2-\sinh^{-2}m}$, given by the classical momentum of \eqref{PTeq}, which is reminiscent of the Lee-Yang mechanism.

\subsection{Duality of the two-dimensional Faddeev-Volkov model}
\label{sec:duality}

The relation \eqref{FT} is not restricted to chains. Consider the Faddeev-Volkov model on a $Z$-invariant lattice $G$ on a torus, with the weights $w_{x_e}$, where $0<x_e<1$, and with the twisted boundary conditions $s\to s+\eta_1$ and $s\to s+\eta_2$ along the two cycles. As in \eqref{ZFV}, one spin of $G$ and one spin of its dual are fixed to remove the zero modes. Let $V$, $E$ and $V^*$ be the numbers of the sites, edges and faces of $G$, so that $V-E+V^*=0$. We write the weight on each edge as
\begin{equation}
w_{x_e}(s_i-s_j)=\int_{-\infty}^\infty\frac{\dd k_e}{2\pi}\,\hat w_{x_e}(k_e)\,e^{-ik_e(s_i-s_j)}
\end{equation}
and integrate over the free spins. The momenta are conserved at each site, hence $k_e=2\pi(s'_f-s'_{f'})$ with new spins $s'_f$ on the faces, whose twists $h_1$, $h_2$ are the fluxes of $k_e/2\pi$ through the cycles. The $V-1$ independent conservation laws leave $V^*+1$ variables, the $V^*-1$ free face spins and the two fluxes, with unit Jacobian, since the face boundaries with one face omitted and two cycles generating the homology of the torus form an integral basis of the cycle space of $G$. The powers of $2\pi$ cancel by $V-E+V^*=0$, and the original twists enter only via $e^{-2\pi i(\eta_1h_2-\eta_2h_1)}$. Using \eqref{FT} we obtain
\begin{equation}
Z_G(\eta_1,\eta_2)=C_G\int_{\mathbb R^2}\dd^2h\;e^{-2\pi i(\eta_1h_2-\eta_2h_1)}\,Z_{G^*}(h_1,h_2) ,
\label{KW}
\end{equation}
where $C_G=\prod_e[w_{2x_e-1}(0)]^{1/2}$ and $G^*$ stands for the dual lattice with the weights $w_{1-x_e}$ on the dual edges.

The relation \eqref{KW} is a duality of the Kramers-Wannier type. For planar lattices it was discussed in \cite{Bazhanov:2007mh}. On a torus the new ingredients are the twists, which are exchanged by the duality with the integration over the fluxes. On a ring the same Fourier argument leaves a single independent momentum and gives \eqref{rankone}. In the gauge theory \eqref{KW} is the mirror symmetry of abelian quivers, with the twists exchanged with Fayet-Iliopoulos parameters, see also \cite{Mullahasanoglu:2025ont}.

\paragraph{Self-dual lattice.} The homogeneous square lattice with the weights $w_x$ on the horizontal edges and $w_{1-x}$ on the vertical edges coincides with its dual, and the prefactor in \eqref{KW} is equal to $1$. Therefore on a torus of any size
\begin{equation}
Z(\eta_1,\eta_2)=\int_{\mathbb R^2}\dd h_1\dd h_2\;e^{-2\pi i(\eta_1h_2-\eta_2h_1)}\,Z(h_1,h_2) ,
\label{selfdual}
\end{equation}
i.e. the twisted partition function is invariant under the symplectic Fourier transformation. At zero twist it gives the sum rule $Z_{\FV}=\int Z(h_1,h_2)\,\dd^2h$ for the partition function in \eqref{main}.

\paragraph{Free energy of a tilted lattice.} For a lattice of $M_1\times M_2$ sites the twists produce the tilts $\varepsilon_a=\eta_a/M_a$ of the spin configuration, and at large size
\begin{equation}
Z(\eta_1,\eta_2)\simeq\exp\big[-M_1M_2\,f(\varepsilon_1,\varepsilon_2)\big] ,
\end{equation}
where $f$ is the free energy per site of the tilted lattice. Assuming that the large-volume asymptotics extend to complex tilts near zero, the integral in \eqref{selfdual} is dominated by a saddle point, and we obtain
\begin{equation}
f(\varepsilon_1,\varepsilon_2)=\mathop{\rm ext}_{t_1,t_2}\Big[f(t_1,t_2)+2\pi i\,(\varepsilon_1t_2-\varepsilon_2t_1)\Big] .
\label{legendre}
\end{equation}
Thus near zero tilt $f$ is its own Legendre transform, continued to imaginary tilts.

\paragraph{Stiffness.} Assume that $f$ is twice differentiable at zero tilt and can be continued to imaginary tilts,
\begin{equation}
f(\varepsilon_1,\varepsilon_2)=f(0,0)+\pi\big(\gamma_1\varepsilon_1^2+\gamma_2\varepsilon_2^2\big)+\dots ,
\label{gauss}
\end{equation}
with the stiffness constants $\gamma_1(x)$ and $\gamma_2(x)=\gamma_1(1-x)$. Substituting \eqref{gauss} into \eqref{legendre} we obtain $t_2=-i\varepsilon_1/\gamma_2$ and $t_1=i\varepsilon_2/\gamma_1$ at the saddle point, and
\begin{equation}
\gamma_1(x)\,\gamma_1(1-x)=1 .
\end{equation}
In particular, at the isotropic point $x=1/2$ the stiffness is fixed, $\gamma_1=\gamma_2=1$, for all values of $b$.

\paragraph{Quasi-classical limit.} Write $\log w_x(s)=\log w_x(0)-\tau_xs^2/2+\dots$ at small $s$. At $b\to0$ the higher terms are suppressed and $\tau_x\to2\pi\tan(\pi x/2)$, so that the Faddeev-Volkov model on a $Z$-invariant lattice becomes the Gaussian model with the conductances $2\pi\tan(\pi x_e/2)$ on the edges. These are the critical weights of Kenyon \cite{Kenyon:2002}, and on the square lattice $\gamma_1(x)\to\tan(\pi x/2)$ at $b\to0$, in agreement with the duality.

\paragraph{Stiffness from the $Z$-invariance.} The duality fixes only $\gamma_1\gamma_2$. The ratio follows from the $Z$-invariance and the inversion relations, as the free energy per site does \cite{Baxter:1978xr,Bazhanov:2007mh,Bazhanov:2007vg}. In the isoradial embedding the edge $e$ is a diagonal of a unit rhombus with the angle $\theta_e=\pi x_e$, see Figure~\ref{fig:rhombus}. A uniform tilt $\xi\in\mathbb R^2$ is introduced by the replacement $s_i-s_j\to s_i-s_j+\xi\cdot d_e$ in the weights, where $d_e=2\cos(\theta_e/2)\,u_e$ is the vector of the edge. On a torus this is the twist $\eta_a=\xi\cdot\omega_a$ along the period $\omega_a$, and the tilted model is again $Z$-invariant. Following Baxter, we assume that in the thermodynamic limit the free energy is, to second order in $\xi$, a sum of local contributions of the rhombi,
\begin{equation}
\lim_{V\to\infty}\frac1V\Big[\log\frac{Z(\xi)}{Z(0)}+\pi\sum_e \xi^{T}q_e\,\xi\Big]=o(|\xi|^2),
\label{local}
\end{equation}
with $q_e=A(\theta_e)\,u_eu_e^{T}+B(\theta_e)\,v_ev_e^{T}$ by the symmetries of the rhombus. The $Z$-invariance enters through this assumption, since $q_e$ depends only on the rhombus of the edge. We assume that this local form is compatible with the inversion and star-triangle moves when they are applied in every cell of a periodic array, so that their effect survives the thermodynamic limit. The functions $A$ and $B$ are constrained as follows.
\begin{itemize}
\item Inversion relations. $w_x\,w_{-x}=1$ removes two rhombi with the angles $\pm\theta$, and $\hat w_x\,\hat w_{2-x}={\rm const}$, which follows from the analytic continuation of \eqref{FT}, removes a spin with two edges, i.e. rhombi with $\theta$ and $2\pi-\theta$. Hence
\begin{equation}
A(-\theta)=-A(\theta),\qquad A(2\pi-\theta)=-A(\theta) ,
\end{equation}
and the same relations for $B$.
\item Star-triangle relation. The move flips three rhombi, $\theta\to\pi-\theta$ and $u\leftrightarrow v$, see Figure~\ref{fig:flip}, and
\begin{equation}
\sum_{k=1}^3\Big[C(\theta_k)\,u_ku_k^{T}-C(\pi-\theta_k)\,v_kv_k^{T}\Big]=0
\label{Crel}
\end{equation}
for the three rhombi of a star, $\theta_1+\theta_2+\theta_3=2\pi$, where $C(\theta)=A(\theta)-B(\pi-\theta)$. This relation is used below for the honeycomb and triangular lattices. Within the local ansatz the result for the square lattice uses only the inversion relations, the duality and the assumption of analyticity.
\item Duality. On the square lattice the edge vectors are $2\cos(\pi x/2)\,\hat e_1$ and $2\sin(\pi x/2)\,\hat e_2$, and comparing \eqref{local} with \eqref{gauss} gives
\begin{equation}
\gamma_1=\frac{P(\pi x)}{4\cos^2(\pi x/2)},\qquad \gamma_2=\frac{P(\pi-\pi x)}{4\sin^2(\pi x/2)},
\end{equation}
with $P(\theta)=A(\theta)+B(\pi-\theta)$,
and the relation $\gamma_1\gamma_2=1$ becomes $P(\theta)\,P(\pi-\theta)=4\sin^2\theta$.
\end{itemize}
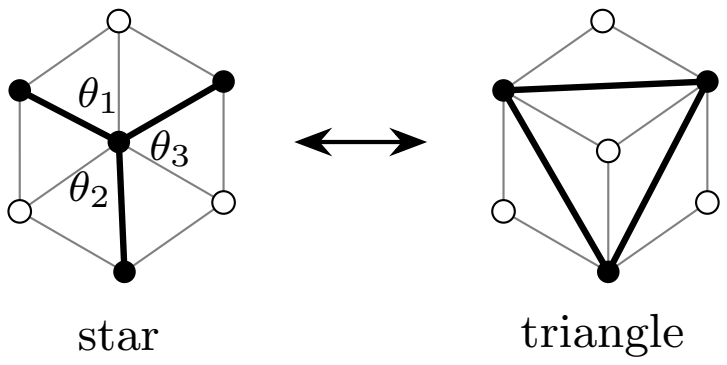
\begin{figure}[ht]
\centering
\begin{tikzpicture}[scale=0.8]
\def\ea{90}\def\eb{215}\def\ec{330}
\begin{scope}
\coordinate (O) at (0,0);
\coordinate (A) at (\ea:1); \coordinate (B) at (\eb:1); \coordinate (C) at (\ec:1);
\coordinate (AB) at ($(A)+(B)$); \coordinate (BC) at ($(B)+(C)$); \coordinate (CA) at ($(C)+(A)$);
\draw[gray] (O)--(A) (O)--(B) (O)--(C) (A)--(AB)--(B) (B)--(BC)--(C) (C)--(CA)--(A);
\draw[very thick] (O)--(AB) (O)--(BC) (O)--(CA);
\node[font=\footnotesize] at ($0.5*(A)+0.2*(B)$) {$\theta_1$};
\node[font=\footnotesize] at ($0.5*(B)+0.2*(C)$) {$\theta_2$};
\node[font=\footnotesize] at ($0.5*(C)+0.2*(A)$) {$\theta_3$};
\node[spin] at (O) {}; \node[spin] at (AB) {}; \node[spin] at (BC) {}; \node[spin] at (CA) {};
\node[dual] at (A) {}; \node[dual] at (B) {}; \node[dual] at (C) {};
\node[font=\small] at (0,-1.6) {star};
\end{scope}
\draw[{Stealth[length=2.5mm]}-{Stealth[length=2.5mm]},thick] (1.45,0)--(2.55,0);
\begin{scope}[xshift=4cm]
\coordinate (A) at (\ea:1); \coordinate (B) at (\eb:1); \coordinate (C) at (\ec:1);
\coordinate (AB) at ($(A)+(B)$); \coordinate (BC) at ($(B)+(C)$); \coordinate (CA) at ($(C)+(A)$);
\coordinate (P) at ($(A)+(B)+(C)$);
\draw[gray] (P)--(AB) (P)--(BC) (P)--(CA) (A)--(AB)--(B) (B)--(BC)--(C) (C)--(CA)--(A);
\draw[very thick] (AB)--(BC)--(CA)--cycle;
\node[dual] at (P) {};
\node[spin] at (AB) {}; \node[spin] at (BC) {}; \node[spin] at (CA) {};
\node[dual] at (A) {}; \node[dual] at (B) {}; \node[dual] at (C) {};
\node[font=\small] at (0,-1.6) {triangle};
\end{scope}
\end{tikzpicture}
\caption{The star-triangle move as a flip of three rhombi in a hexagon, with the spins in black and the face centers in white. The three external spins are unchanged, the central spin is replaced by a face center, and the three rhombi exchange their diagonals, so that $\theta_k\to\pi-\theta_k$ and $u_k\leftrightarrow v_k$. Lattice edges are thick.}
\label{fig:flip}
\end{figure}

Let us write $P(\theta)=2\sin\theta\,e^{\rho(\theta)}$. The inversion relations show that $P$ is odd and has the period $2\pi$, hence $\rho$ is even. Together with $\rho(\pi-\theta)=-\rho(\theta)$, which is the duality, this gives
\begin{equation}
\rho(\theta+\pi)=-\rho(\theta) .
\end{equation}
As in the inversion relation method, we assume that $\rho$ is analytic and bounded in the strip $0\le{\rm Re}\,\theta\le\pi$. Then $\rho$ is a bounded entire function, hence a constant, and the antiperiodicity gives $\rho=0$. Therefore $P(\theta)=2\sin\theta$ and
\begin{equation}
\gamma_1(x)=\tan\frac{\pi x}{2}\qquad\text{for all } b .
\label{stiff}
\end{equation}
Within these assumptions the stiffness does not depend on $b$ and coincides with its quasi-classical value.

\paragraph{Other lattices.} On the honeycomb lattice the stars centered on one sublattice, and on the triangular lattice the upward triangles, cover each edge once. Applying \eqref{Crel} to these stars in the corresponding orientation, one finds that the terms with $C$ cancel, and
\begin{equation}
\sum_eq_e=\frac12\sum_e\Big[P(\theta_e)\,u_eu_e^{T}+P(\pi-\theta_e)\,v_ev_e^{T}\Big],
\end{equation}
which equals $\sum_e\sin\theta_e$ times the unit matrix. Since $\sin\theta_e$ is the area of the rhombus, the stiffness is isotropic in the embedding, with the density $1$ per unit area. Equivalently, to quadratic order and in the thermodynamic limit, $\log[Z(\xi)/Z(0)]=-\pi\sum_e\tan(\theta_e/2)\,(\xi\cdot d_e)^2$ is the Dirichlet energy with Kenyon's conductances.
For the triangular lattice with the weights $w_{x_1}$, $w_{x_2}$, $w_{x_3}$ on the edges along the directions $(1,0)$, $(0,1)$, $(1,1)$, where $x_1+x_2+x_3=1$, and with the tilts $\varepsilon_1$, $\varepsilon_2$ per lattice step this gives
\begin{equation}
f(\varepsilon)-f(0)=\pi\Big[(t_1+t_3)\,\varepsilon_1^2+2t_3\,\varepsilon_1\varepsilon_2+(t_2+t_3)\,\varepsilon_2^2\Big]
\label{stifftri}
\end{equation}
up to higher orders, with $t_k=\tan(\pi x_k/2)$.
The triangular lattice is not self-dual, so that \eqref{stifftri} tests the local ansatz \eqref{local} beyond the self-dual square lattice.

We have tested \eqref{stiff} and \eqref{stifftri} by Monte Carlo simulations on the square and triangular lattices and found agreement within the statistical errors.

\section{Charge conjugation and the star-triangle relation}
\label{sec:charge}

Zwiebel \cite{Zwiebel:2011wa} refined the index of $SU(N)$ theories by the charge conjugation operator $C$. For $N\ge3$ the operator $C$ is an outer automorphism. The charged characters are the traces of an element $K_C$, and according to the conjecture of that paper the gauge integral becomes an integral over $G(N)=Sp(N-1)$ for odd $N$ and $SO(N+1)$ for even $N$. A pair of fields exchanged by $C$ contributes elliptic gamma functions with the nomes $p^2$, $q^2$ at the eigenvalues of $K_C^2$. Indices with outer-automorphism twists were also studied for theories of class $\mathcal S$ \cite{Mekareeya:2012tn}.

\paragraph{$SU(2)$.} Here the operator $C$ is inner. By the duplication formula $\Gamma(z^2;p^2,q^2)=\Gamma(\pm z;p,q)$ the charged star-triangle relation is \eqref{STR} at special parameter values.

\begin{figure}[t]
\centering
\begin{tikzpicture}[x=0.78cm,y=0.78cm,
  gnode/.style={circle,draw,thick,minimum size=9.5mm,inner sep=0pt,font=\footnotesize},
  fnode/.style={rectangle,draw,thick,minimum size=5.5mm,inner sep=1pt,font=\footnotesize}]
\node[gnode] (g) at (0,0) {$SU(3)$};
\node[fnode] (f1) at (-1.9,0.95) {$4$}; \node[fnode] (f2) at (-1.9,-0.95) {$4$};
\draw[thick,-{Stealth[length=2mm]}] (f1)--(g) node[midway,above,font=\footnotesize]{$Q_i$};
\draw[thick,-{Stealth[length=2mm]}] (g)--(f2) node[midway,below,font=\footnotesize]{$\tilde Q_i$};
\draw[{Stealth[length=1.8mm]}-{Stealth[length=1.8mm]},red!70!black,thick] (-2.4,0.5) to[bend right=40] node[left,font=\small]{$C$} (-2.4,-0.5);
\draw[-{Stealth[length=2.5mm]},thick] (1.0,0)--(2.6,0) node[midway,above,font=\footnotesize]{$I_C$} node[midway,below,font=\footnotesize]{$p^2,q^2$};
\node[gnode] (s) at (3.6,0) {$Sp(2)$};
\node[fnode] (h1) at (5.5,0.95) {$4$}; \node[fnode] (h2) at (5.5,-0.95) {$2$};
\draw[thick] (s)--(h1) node[midway,above,font=\footnotesize]{$a_i$};
\draw[thick] (s)--(h2) node[midway,below,font=\footnotesize]{$p,q$};
\node[font=\scriptsize,align=center,right=1mm] at (h2.east) {from the\\ vector\\ multiplet};
\end{tikzpicture}
\caption{The charged index of the $SU(3)$ theory with four flavors is, up to four singlets, the index of $Sp(2)$ with six fundamental chiral multiplets at the nomes $p^2$, $q^2$, two of them from the vector multiplet.}
\label{fig:charge}
\end{figure}
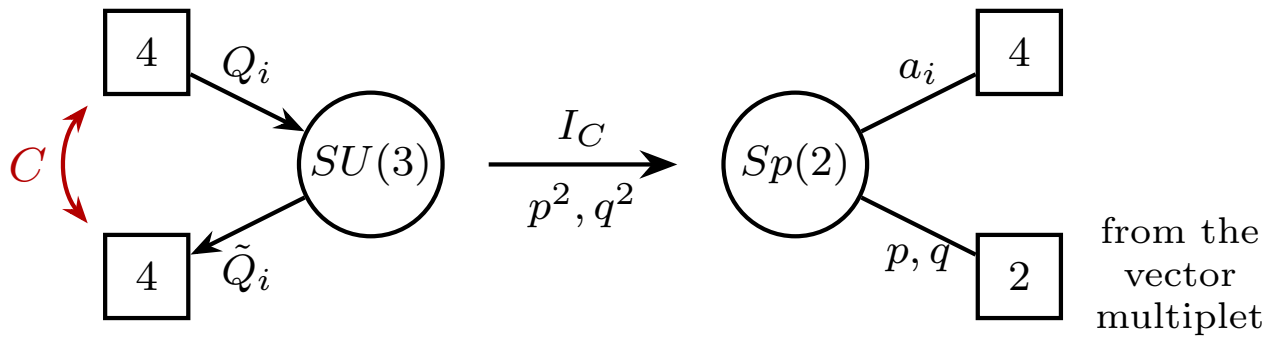

\paragraph{$SU(3)$ with four flavors.} Consider, as suggested in that paper for SQCD, the $SU(3)$ theory with four fundamental chiral multiplets $Q_i$ and four antifundamental chiral multiplets $\tilde Q_i$ with the fugacities $s_i$ and $t_i$, where $\prod_is_it_i=pq$. The theory confines to the mesons $M_{ij}$ and the baryons $B^i$, $\tilde B_i$ \cite{Seiberg:1994pq}. We let $C$ act by $Q_i\leftrightarrow\tilde Q_i$, with $C^2=1$. Hence we set $s_i=t_i$ and write $a_i=s_i^2$, so that $a_1a_2a_3a_4=pq$. The element $K_C$ depends on one variable $z$ on the unit circle, as for $G(3)=Sp(2)$, and $K_C^2$ has the eigenvalues $-z$, $-z^{-1}$ and $1$ on the fundamental representation. The electric charged index is
\begin{multline}
I_C=\frac{(p^2;p^2)_\infty(q^2;q^2)_\infty}{2}\prod_{i=1}^4\Gamma(a_i;p^2,q^2)\\
\times\oint\frac{\dd z}{2\pi iz}\,\frac{\prod_{i=1}^4\Gamma(-a_iz^{\pm1};p^2,q^2)}{\Gamma(z^{\pm1};p,q)\,\Gamma(-z^{\pm1};p^2,q^2)} .
\label{IC}
\end{multline}
For $SU(3)$ one finds on the adjoint representation \cite[Appendix~B]{Zwiebel:2011wa}, where we write $t$ and $z$ for $x$ and $z_1$ of that paper,
\begin{equation}
\det(1-tK_C)=(1-t^2)\prod_{\epsilon=\pm1}(1-tz^\epsilon)(1+t^2z^\epsilon) .
\end{equation}
The product of these determinants over $t=p^n$ and $t=q^n$ with $n\ge1$, together with the $Sp(2)$ Haar measure, gives the factor $(p^2;p^2)_\infty(q^2;q^2)_\infty/2$ and the denominator in \eqref{IC}.
On the confined side the diagonal mesons $M_{ii}$ are invariant under $C$, while the off-diagonal mesons and the baryons are exchanged in pairs. Thus
\begin{multline}
I_C=\prod_{i=1}^4\Gamma(a_i;p,q)\prod_{1\le i<j\le4}\Gamma(a_ia_j;p^2,q^2)\\
\times\prod_{i=1}^4\Gamma(pq/a_i;p^2,q^2) .
\label{ICconf}
\end{multline}
To prove the equality we use the duplication formula at the nomes $p^2$, $q^2$,
\begin{multline}
\frac{1}{\Gamma(z^{\pm1};p,q)\,\Gamma(-z^{\pm1};p^2,q^2)}\\
=\frac{\Gamma(-pz^{\pm1};p^2,q^2)\,\Gamma(-qz^{\pm1};p^2,q^2)}{\Gamma(z^{\pm2};p^2,q^2)} .
\end{multline}
Since the substitution $z\to-z$ leaves the measure invariant, \eqref{IC} is the elliptic beta integral with the nomes $p^2$, $q^2$ and the six parameters $a_1,\dots,a_4,p,q$, whose product is $p^2q^2$. Thus, up to the factor $\prod_i\Gamma(a_i;p^2,q^2)$ of four singlets, the charged index of the $SU(3)$ theory is the index of the $SU(2)$ theory with six fundamental chiral multiplets at the nomes $p^2$, $q^2$, two of which come from the vector multiplet, see Figure~\ref{fig:charge}. The evaluation of the integral, together with the relations
\begin{gather}
\prod_{\epsilon_1,\epsilon_2\in\{0,1\}}\Gamma(p^{\epsilon_1}q^{\epsilon_2}a;p^2,q^2)=\Gamma(a;p,q),\nonumber\\
\Gamma(pqa;p^2,q^2)\,\Gamma(pq/a;p^2,q^2)=1
\end{gather}
and $\Gamma(pq;p^2,q^2)=1$, gives \eqref{ICconf}. In terms of the lattice model the equality of the charged indices is the star-triangle relation \eqref{STR} at the nomes $p^2$ and $q^2$, where the third leg of the star is frozen at $\alpha_3=\eta'/2$ and at the complex value $e^{i\sigma_3}=(p/q)^{1/2}$ of its spin, with $e^{-2\eta'}=p^2q^2$. Here $a_{1,2}=e^{-\alpha_1\pm i\sigma_1}$ and $a_{3,4}=e^{-\alpha_2\pm i\sigma_2}$, so that the balancing condition gives $\alpha_1+\alpha_2+\alpha_3=\eta'$.

\paragraph{Odd $N$ and lattice models.} For $SU(2M+1)$ we conjecture the same structure, up to the corresponding singlet factors. We have shown it only for $M=1$. The charged vector multiplet becomes the vector multiplet of $Sp(2M)$ with the nomes $p^2$, $q^2$ together with two fundamental chiral multiplets with the fugacities $p$ and $q$, and $N_f$ pairs of flavors become $N_f$ fundamental chiral multiplets of $Sp(2M)$. The confining $SU(2M+1)$ theory with $2M+2$ flavors goes to the confining $Sp(2M)$ theory with $2M+4$ fundamental chiral multiplets, and the Seiberg duality between $SU(N)$ and $SU(N_f-N)$ goes to the Intriligator-Pouliot duality between $Sp(2M)$ and $Sp(N_f-N-1)$ for even $N_f$ \cite{Intriligator:1995ne}. For the lattice models this suggests that, with the insertion of $C$, the $SU(2M+1)$ multi-spin model becomes an $Sp(2M)$ multi-spin model at the squared nomes with an extra site field. For $M=1$ the local identity is the star-triangle relation with the frozen third leg derived above. We have not worked out the case of even $N$, where the spins would be in $SO(N+1)$. It would be interesting to complete this analysis and to check the statement for the multi-spin models of \cite{Bazhanov:2011mz}.

\section{Concluding remarks}
\label{sec:concl}

We have studied the partition function of lattice models from the gauge/YBE correspondence in two limits of the nomes and in the thermodynamic limit. The central charges are additive $Z$-invariant functions on the lattice. Near $p=q=1$ the partition function of the Bazhanov-Sergeev model is expressed via the central charges and two hyperbolic partition functions, one of them the Faddeev-Volkov model. For a particular scaling at $p\to0$ the lattice reduces to $q$-Hermite chains. For the Faddeev-Volkov chains the mirror symmetry gives the thermodynamic limit and the P\"oschl-Teller equation, and on the two-dimensional lattice it gives a duality which, together with the $Z$-invariance, determines the stiffness under assumptions of locality and analyticity. Finally, the charged index of Zwiebel turns the $SU(3)$ confining duality into the star-triangle relation at the squared nomes.

There are several directions to extend our work. It would be interesting to repeat the analysis for other solutions of the star-triangle relation obtained via the gauge/YBE correspondence, for instance for the multi-spin solutions \cite{Bazhanov:2011mz,Gahramanov:2017idz}, the lens elliptic gamma function solutions \cite{Yamazaki:2013nra,Kels:2017vbc,Gahramanov:2016ilb} and the solutions related to the lens space $L(r,-1)$ \cite{Cetin:2026ctu,Cetin:2026cix}.

For $M=2$ and $x_1=x_2$ the integral \eqref{rankone} appears to have the form of the integral representations of the relativistic conical function \cite{Ruijsenaars:conical}, a joint eigenfunction of the difference operators of the $A_1$ relativistic Calogero-Moser system. It would be interesting to understand whether the chains at $b\ne1$ or $x_j\ne1/2$ give a relativistic version of the P\"oschl-Teller problem, and which deformations of the chain give other shape-invariant potentials, such as Scarf~II \cite{Cooper:1994eh}. At $p\to0$ the choice of $X_e=1$ on three edges and $X_e=-1$ on one edge at each site of the square lattice, with the Dirichlet edges forming a perfect matching, gives a connected two-dimensional model for which the star-triangle relation is not available, and it would be interesting to know whether it is integrable.

In these limits there appear three different three-dimensional pictures, namely the Coulomb branch, the half-index and the abelian mirror pairs. It would be interesting to understand whether they follow from a single reduction of the four-dimensional quiver gauge theory.

Some results rely on assumptions, namely the uniformity of the estimates in Section~\ref{sec:limit}, the locality and analyticity in Section~\ref{sec:duality} and the general case of Section~\ref{sec:charge}, and it would be interesting to prove them.

\begin{acknowledgments}
The work of Ilmar Gahramanov and Mustafa Mullahasanoglu is supported by the Istanbul Integrability and Stringy Topics Initiative (\href{https://istringy.org}{istringy.org}). Ilmar Gahramanov is supported by the Scientific and Technological Research Council of T\"urkiye (T\"UB\.ITAK) under grant number 123F436. Mustafa Mullahasanoglu thanks Masahito Yamazaki for his hospitality at the Kavli Institute for the Physics and Mathematics of the Universe, where part of this work was carried out during a visit supported by IBM-UTokyo-sponsored research. Anthropic's Claude and OpenAI's ChatGPT assisted the authors with the analytic computations and numerical tests, as well as with writing and editing the manuscript. This work was also supported in part by access to Anthropic's Claude models provided through the Claude Team plan for scientists program.
\end{acknowledgments}

\bibliography{biblio}

\end{document}